\documentclass[pdflatex,sn-mathphys-num]{sn-jnl}

\usepackage{graphicx}%
\usepackage[cal=rsfs,scr=rsfso]{mathalfa}%
\usepackage{multirow}%
\usepackage{amsmath,amssymb,amsfonts}%
\usepackage{amsthm}%
\usepackage{mathrsfs}%
\usepackage[title]{appendix}%
\usepackage{xcolor}%
\usepackage{textcomp}%
\usepackage{manyfoot}%
\usepackage{booktabs}%
\usepackage{algorithm}%
\usepackage{algorithmicx}%
\usepackage{algpseudocode}%
\usepackage{listings}%
\usepackage{wrapfig}
\usepackage{titlesec}
\usepackage[dvipsnames]{xcolor}
\usepackage{array}

\theoremstyle{thmstyleone}%

\theoremstyle{thmstyletwo}%

\theoremstyle{thmstylethree}%

\begin{document}

\title[Article Title]{Semantically-driven Scientific Workflows with MDS-Onto: Suspension Formulation and Polymer Degradation Studies}

\title[Article Title]{Semantically-driven Scientific Workflows in Materials Data Science: Spanning historical and Sparse datasets from Experimental Studies}

\author*[1,2]{\fnm{Erika} \sur{I. Barcelos}\email{eib14@case.edu}}
\author[1,2]{\fnm{Quynh} \sur{D. Tran}\email{qdt@case.edu}}
\author[1,2]{\fnm{Hein} \sur{Htet Aung}\email{hxh483@case.edu}}
\author[1,2]{\fnm{Van} \sur{D. Tran}\email{vxt101@case.edu}}
\author[1,2]{\fnm{Gabriel} \sur{Ponon}\email{gop2@case.edu}}
\author[1,2] {\fnm{Rishabh} \sur{Kundu}\email{rxk857@case.edu}}

\author[1,2]{\fnm{Meredith} \sur{Francis}\email{maf203@case.edu}}
\author[1,2]{\fnm{Isabella} \sur{Giammattei}\email{img24@case.edu}}

\author[1,2]{\fnm{Redad} \sur{Mehdi}\email{mxm1684@case.edu}}
\author[1,2]{\fnm{Ozan} \sur{Dernek}\email{oxd37@case.edu}}
\author[2,3]{\fnm{Shawn G} \sur{Liang}}\email{sgl57@case.edu}
\author[1,2]{\fnm{Kyle R.} \sur{Henrikson} \email{krg115@case.edu}}
\author[4]{\fnm{Prateek} \sur{Dwivedi}\email{pxd282@case.edu}}
\author[2,3]{\fnm{Yinghui} \sur{Wu}\email{yxw1650@case.edu}}
\author[4]{\fnm{Christopher} \sur{Wirth}\email{clw22@case.edu}}
\author[1,2,3]{\fnm{Roger H.} \sur{French}}\email{rxf131@case.edu}
\author[1,2]{\fnm{Laura S.} \sur{Bruckman}}\email{lsh41@case.edu}

\affil*[1]{\orgdiv{Department of Materials Science and Engineering}, \orgname{Case Western Reserve University}, \orgaddress{\street{10900 Euclid Avenue}, \city{Cleveland}, \postcode{44106}, \state{Ohio}, \country{United States}}}

\affil*[2]{\orgdiv{Materials Data Science for Stockpile Stewardship Center of Excellence}, \orgname{Case Western Reserve University}, \orgaddress{\street{10900 Euclid Avenue}, \city{Cleveland}, \postcode{44106}, \state{Ohio}, \country{United States}}}

\affil[3]{\orgdiv{Department of Computer and Data Sciences}, \orgname{Case Western Reserve University}, \orgaddress{\street{10900 Euclid Avenue}, \city{Cleveland}, \postcode{44106}, \state{Ohio}, \country{United States}}}

\affil[4]{\orgdiv{Department of Chemical and Biomedical Engineering}, \orgname{Case Western Reserve University}, \orgaddress{\street{10900 Euclid Avenue}, \city{Cleveland}, \postcode{44106}, \state{Ohio}, \country{United States}}}

\abstract{
    Despite recent advances in AI and data sciences, the reproducibility of scientific studies remains a challenge. 
    A wide variety of factors contribute to scientists' inability to replicate results, including poor data management practices, non-machine-understandable data formats, and a lack of standards or terminologies. 
    In addition, due to a lack of effective metadata management, scientists typically are not able to use historical datasets to expand the scientific foundation of their studies; answering any question requires beginning new experimentation to produce new data, without the quantitative use of historical data. 
    In this work, we illustrate how scientific studies using semantic data management and the MDS-Onto Open Framework provide a semantic framework of study protocols formed by a collection of open-source tools designed to promote ontology-driven, RDF FAIR linked data throughout all the stages in scientific research studies. 
    This semantic framework is founded on Study Protocols and provides a holistic approach that leverages historical data, advanced statistics, and machine learning to maximize the value of data and extract knowledge from scientific investigations through FAIR linked data. 
    Herein, we introduce the tools as well as their usability and practical implementations for different communities with various levels of knowledge and experience in linked data and ontology development. 
    We exemplify the usage of the tools and the relevance of the semantic framework in two real-world experimental studies: the development and characterization of silica suspensions and the extraction of insights from historical PMMA degradation studies with semantic reasoning. 
    }


\maketitle

\section*{Introduction}\label{sec1}%

    Progress in scientific studies is achieved with discoveries and breakthroughs in a field, yet progress is impeded if scientists are unable to fully extract the knowledge contained within the datasets of their scientific research. 
    In the majority of scientific fields and studies, such as materials science, experimentation to validate and test a hypothesis is crucial to determining the next steps and gaining insights about successes and failures. 
    However, the culture that governs scientific research still focuses predominantly on validating or rejecting the proposed hypotheses while not also ensuring that data acquisition and management are  being properly conducted to enable future hypotheses and theories. 
     
    Even in today's AI-driven landscape, \textbf{Trial-and-Error} is still widely employed in research, and is one of the main drivers of empirical investigations\cite{wangDataDrivenMaterialsInnovation2022b}. 
    It involves interactive learning from experimental or computational results obtained with different scientific methods and approaches in a controlled environment.  
    The information and knowledge acquired by data analysis when testing and validating a hypothesis is used to guide future trials and attempts. 
    While functional, this approach generates operational inefficiencies that drain associated resources, such as materials, energy, and time. 
    It can also mask potential outcomes if the experimental parameter space is not fully explored, leading scientists to miss a global, optimal solution.

    In an effort to overcome those challenges, some scientists utilize a \textbf{Design of Experiment (DoE)} approach \cite{canoDesignExperiments2012a, hicksFundamentalConceptsDesign1964a}. 
    A DoE is a statistically informed approach to design, plan, and conduct experiments proposed by the scientist. 
    It helps identify statistically significant relationships between predictor variables and expected responses, and determines the sample size (i.e., the number of samples) and the number of measurements required for the study to improve the statistical power and address critical questions.
    Therefore, DoEs maximize the information collected and allow variables to vary simultaneously in a controlled environment. 
    Statistical approaches such as ANOVA, regression and classification methods are used to analyze the data and determine significant relationships and underlying mechanisms that should be prioritized for further investigation. 
    Although it significantly improves efficiency over trial-and-error, it still requires a substantial investment of resources ( such as materials, energy, time). 

    For a large parameter space, the number of experiments grows rapidly, making it difficult and expensive to manage. 
    A DoE also has limitations when fitting the data to statistical models, which are often too simplistic to represent the data or have restrictions that cannot be satisfied in many real-world scenarios, due to complex, heterogeneous circumstances or conditions. 
    
    Here we go beyond simple DoE to propose \textbf{Semantically-driven Study Protocols}, based on FAIR linked data backed by scientific ontologies and semantic web technologies, since these modern approaches can provide a more efficient scientific approach in which historical data are foundational to all new scientific studies. 
    Study Protocols emerged in the field of medicine and were motivated by the urgent need to improve data practices in medical studies, reducing inefficiencies, and improving reproducibility \cite{baker1500ScientistsLift2016}. 
    It is based on developing a comprehensive approach and plan to design experimental procedures and studies, considering materials, methods used, results, statistical analysis, personal and administrative processes, and ethical considerations. 
    The principles of study protocols are highly applicable to most scientific areas, as the primary focus is providing guidance and recommendations when designing a \textbf{new} study. 
    
    Although historical knowledge, based on a scientist's prior experience, might be used to guide new designs, historical data are rarely used or incorporated in a new study.
    Nevertheless, leveraging \textbf{historical data} is crucial to accelerate and broaden scientific discovery and improve reproducibility. 
    The use of historical (meta)data can reduce costs by avoiding experimental replication of measurements and duplication of results that already exist in the results of prior studies. 
    In addition, the use of historical data to validate the planned study and analyses (such as statistical, machine learning, or deep learning) enables scientists to reduce or even avoid unsuccessful studies. 
    However, there are several challenges in reusing past data, some of which include:
    
    \begin{itemize}
        \item The original scientists who conducted the study are no longer accessible, which means that questions about missing or unclear (meta)data are moot, and new studies are constrained by the successful use of laboratory notebooks and publications, which mostly contain final results, not all required (meta)data;  
        \item Documentation gaps with metadata that are not properly and extensively recorded. 
        If intermediate steps, methodologies, and procedures were not properly documented or are not accessible, the value of the data is significantly reduced; 
        \item The lack of adherence to standards or conventions for metadata or variable names (terms) in previous studies introduces challenges for aggregation and reuse of data. 
    \end{itemize}

    Regardless of the field, this scenario frequently reflects the reality of research. 
    The lack of metadata policies, implementation procedures, and monitoring protocols leads to increasing challenges in research reproducibility and transparency. 
    The absence of standard terminologies, inaccurate and improperly recorded metadata documentation, inaccessible data and processes, and data stored in formats that are not machine-readable are some of the barriers to data reusability and interoperability that can lead to significant efficiency losses for organizations and significant delays in scientific progress.

    Data management plans, in particular the Data Management Association's - Data Management Body of Knowledge (DAMA-DMBOK2)\cite{suegeuensDataManagementBook2024}, emerged as a potential solution to minimize some of the aforementioned issues. 
    By providing comprehensive guidelines and recommendations through a domain-agnostic cross-functional framework, DAMA provides guidance to properly and securely manage data throughout its entire lifecycle, from initial acquisition to analysis, modeling, and insight generation for decision support.

    Similarly, another set of guidelines designed specifically to maximize research data usability, accessibility, discoverability, and reusability are the FAIR principles.  
    FAIR (Findable, Accessible, Interoperable, and Reusable)\cite{wilkinsonFAIRGuidingPrinciples2016, jacobsenFAIRPrinciplesInterpretations2020} is a set of guiding principles proposed in 2016 to improve the usability of digital assets. 
    Similarly to DAMA, FAIR principles are not prescriptive standards, regulations, or technology manuals. 
    Instead, they offer a conceptual pathway and general recommendations to improve the utility of data.  
    The principle-based nature of FAIR allows for subjective interpretations, leading to a variety of implementation procedures that are widely divergent between scientific groups. 
    At their core, the FAIR principles are fundamentally rooted in Linked Data \cite{zaidmanLinkedData}. 
        
    Linked Data is the foundation layer of the semantic web\cite{berners-leeSemanticWeb2001,berners-leePublishingSemanticWeb2001}. 
    It allows pages and resources to be interconnected in a way that can be easily discoverable, accessible, interpretable, and integrated by both people and machines. 
    The model for expressing Linked Data is the Resource Description Framework (RDF) of the World Wide Web Consortium (W3C) \cite{RDFSemanticWeb}. 
    RDF provides a standardized, machine-readable, and accessible resource for representing information and semantically describing concepts in a domain that includes their context and relationships. 
    RDF has many representations and serializations that can be used depending on the use case and application. 
    JavaScript Object Notation for Linked Data (JSON-LD) \cite{manuspornyJSONLD11JSONbased2020} is a serialization format, based on JSON\cite{ISO217782017} that uses RDF as a data model and specifies a syntax that allows data to be represented as an RDF graph and written as a JSON-LD file.  

    Another RDF serialization format similar to JSON-LD but optimized for ontologies and semantic reasoning uses \texttt{.ttl} (referred to as "turtle" files) and OWL2 --- common languages and vocabularies used in Ontologies\cite{davidbeckettRDF11Turtle,pascalhitzlerOWL2Web2012}.     
    
    Ontologies are formal representations of knowledge in a domain that express concepts with their underlying mechanics in a semantically-rich graph theoretic manner.    
    Similarly to JSON-LDs, ontologies are graph-theoretic linked-data representations that allow information to be interconnected efficiently and reliably. 
    Ontologies are widely implemented as the backbone of knowledge graphs, which organize data into a cohesive, interconnected network of information. 
    
    Knowledge graphs (KGs)\cite{hoganKnowledgeGraphs2021} are graph-based models that enable advanced applications in knowledge discovery. 
    Using semantics, KGs allow the identification of new insights and complex relationships by inferring new facts from existing information
    \cite{chenReviewKnowledgeReasoning2020}. 
    They also provide a compelling framework for efficiently extracting information in a large parameter space and detecting inconsistencies in the data. 

    In this work, we introduce MDS-Onto Open(\url{https://cwrusdle.bitbucket.io/}) , a community-driven effort to create FAIR linked data (knowledge graphs) with interoperable terms that have been mapped to BFO-compliant ontologies \cite{rajamohanMaterialsDataScience2025,jacksonobo}.  
    We expand the original concept of Study Protocols to \textbf{semantically-driven Study Protocols}, which represents data-driven and machine-actionable protocols rooted in FAIR linked data that maximize and utilize learning from historical data. 
    Once data is represented as linked data, it can be used to create automated scientific workflows and in semantic reasoning applications, enabling machine reasoning\cite{niharAcceleratingTimeScience2023,ciardiMaterialsDataScience2024}. 

    The objective of this work is to illustrate two exemplar cases that demonstrate how MDS-Onto Open can be used to design ontology-driven study protocols. 
    The first case study (formulated suspension) introduces a general study in which MDS-Onto was employed mainly to organize the knowledge and create FAIR data. 
    The second study (polymer degradation) introduces a more comprehensive and richer implementation, in which linked data and KGs were created for reasoning applications over fitted models of polymer service life prediction. 
    
    We first introduce the MDS-Onto Tools included in this open-source project and their functionality. 
    Next, we describe how those tools can be used concurrently by users with varying levels of ontological or semantic web experience. 
    Finally, we present two practical applications: a formulation suspension study and degradation studies of historical analysis of acrylic data. 
   
\section*{MDS-Onto Open: A holistic framework to create  metadata-rich FAIR linked data }

  \subsection*{Semantically-driven Study protocols}

\begin{figure}[ht!]
        \centering 
        \includegraphics[width=0.8\linewidth]{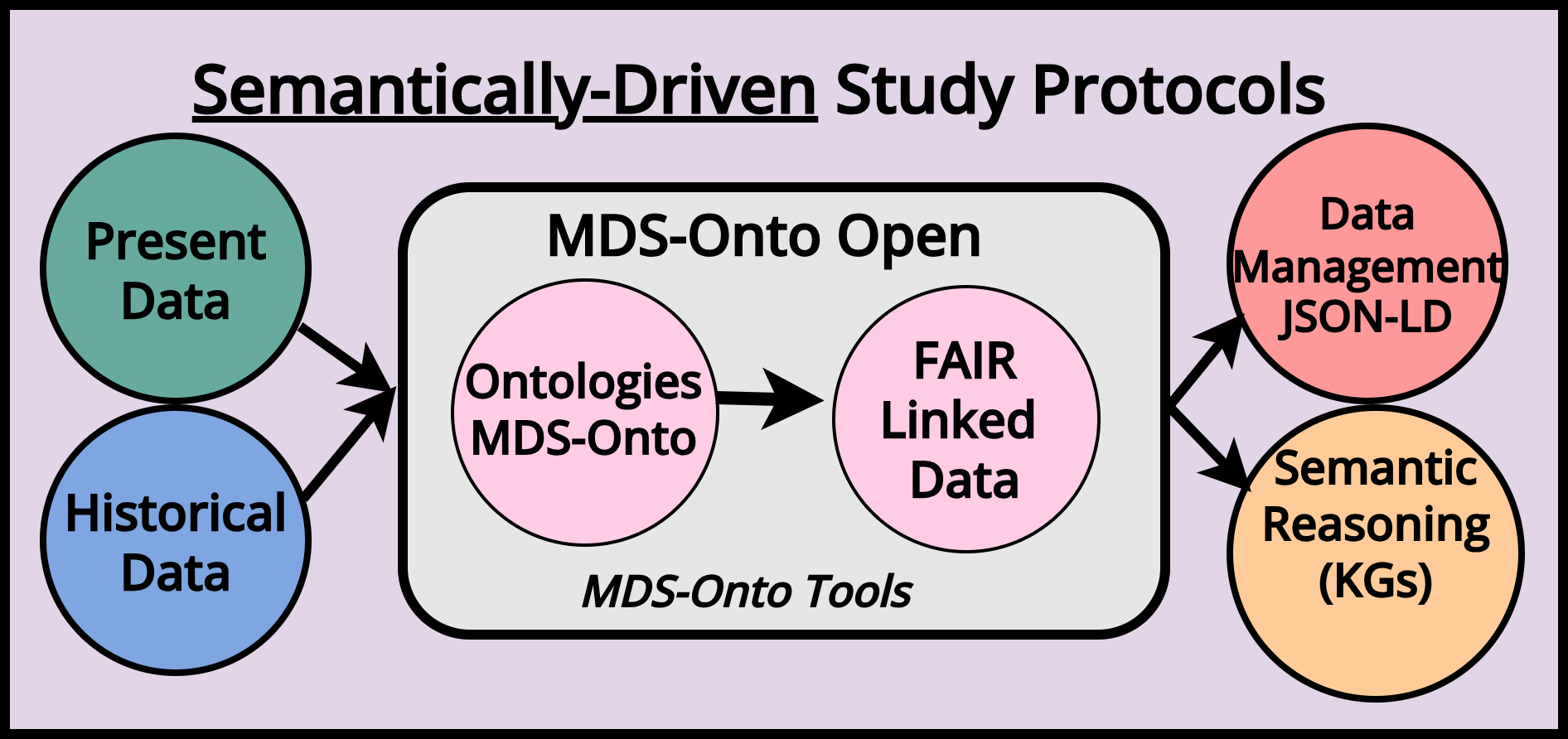}
        \caption{Semantically-Driven Study Protocols. Present and historical data are transformed in FAIR linked data with interoperable variable names. The linked data is used for automated data pipelines and reasoning purposes.}
        \label{fig:studyProtocol}
    \end{figure}

    Semantically-driven study protocols expand the original idea of study protocols to be centered on creating FAIR linked data in all the steps of a scientific study, from experimental design to modeling and insights. 
    Once data is transformed into an "AI-Ready" form, it can be easily incorporated into automated data analysis pipelines and workflows and for semantic reasoning, as illustrated in Figure \ref{fig:studyProtocol}. 
    
    At the core of this framework lie Ontologies, which provide the essential interoperability needed to facilitate domain-specific data to remain reusable and broadly applicable.

    To achieve interoperability, classes (or terms) in the ontologies have to be mapped to superclasses in ``top-level" or ``upper" ontologies such as the Basic Formal Ontology (BFO \cite{otteBFOBasicFormal2022, BasicFormalOntologya}), the Descriptive Ontology for Linguistic and Cognitive Engineering (DOLCE \cite{borgoDOLCEDescriptiveOntology2022}), and the Suggested Upper Merged Ontology (SUMO \cite{SuggestedUpperMerged}). 
    Those ontologies provide a general framework for organizing and structuring knowledge in a general and universal way, using terms such as ``object" or ``material". 
    BFO is an ISO standard that focuses on describing reality, rather than focusing on concepts or mental representations of reality\cite{otteBFOBasicFormal2022,ISO2183822021}, making it one of the most widely adopted top-level ontologies. 
    It contains general classes that can be linked to any domain-level class through realization. 
    One of the limitations of top-level ontologies is their inherent high-level abstraction and generality, which makes working with them complex for new users while also limiting their effectiveness in reasoning applications. 
    
    This is where mid-level ontologies become important. 
    They work as a bridge between low-level ontologies, which are domain-specific, and general top-level ontologies in terms of abstraction. 
    A particular ontology designed as a mid-level extension of BFO that has been adopted by US federal agencies is the Common Core Ontology (CCO) \cite{jensenCommonCoreOntologies2024, MissionCCO, IEEEP31951Standard}. 
    CCO is an overarching ontology formed as a set of 11 sub-ontologies that provides comprehensive coverage of terms across different areas of science. 
    All classes and terms of CCO have been mapped to BFO and therefore are fully interoperable, making it simple for a low-level ontology to be interoperable, just by mapping classes to CCO. 

    The \textbf{Materials Data Science Ontology (MDS-Onto)}\cite{rajamohanMaterialsDataScience2025} is a modular, interoperable, low-level ontology created for the domains of Materials Data Science. 
    The majority of its terms are mapped to CCO, BFO or other BFO-compliant Ontologies, and span diverse domains in Materials Data Science, including characterization (chemical, mechanical, electrical, optical), manufacturing,  Photovoltaics, Geospatial, Advanced Manufacturing, Synchrotron Science, and others. 
    The MDS-Onto Ontology is a core component of \textbf{MDS-Onto Open}, an open-source project built as a collection of code, packages, and tools for the documentation, visualization, validation, and creation of interoperable ontologies and FAIR linked data. 
    The MDS-Onto Open project is the structural backbone of the study protocols approach to scientific investigations. 
    By providing the tools and resources necessary to generate FAIR linked data, it provides a more reliable, transparent, and effective way to systematically manage and organize data and metadata in a study. 

\subsection*{MDS-Onto Tools}

    MDS-Onto Open is designed to address the major gaps in the design of scientific studies and provide an integrated solution for planning statistically significant experimental or computational studies that fully capture (meta)data and draw upon knowledge acquired from past studies to better inform new studies.   
    Once all (meta)data are transformed into a linked data format, it can be used in automated pipelines and scientific workflows for analysis, machine learning, deep learning, and semantic reasoning applications. 
    
    To this end, MDS-Onto Open provides complementary capabilities through seven components that allow documentation, visualization, creation, and validation of ontologies and FAIR linked data, facilitating the creation of more reliable, transparent, and reproducible studies.

    \begin{figure}[ht!]
        \centering
        \includegraphics[width=1.0\linewidth]{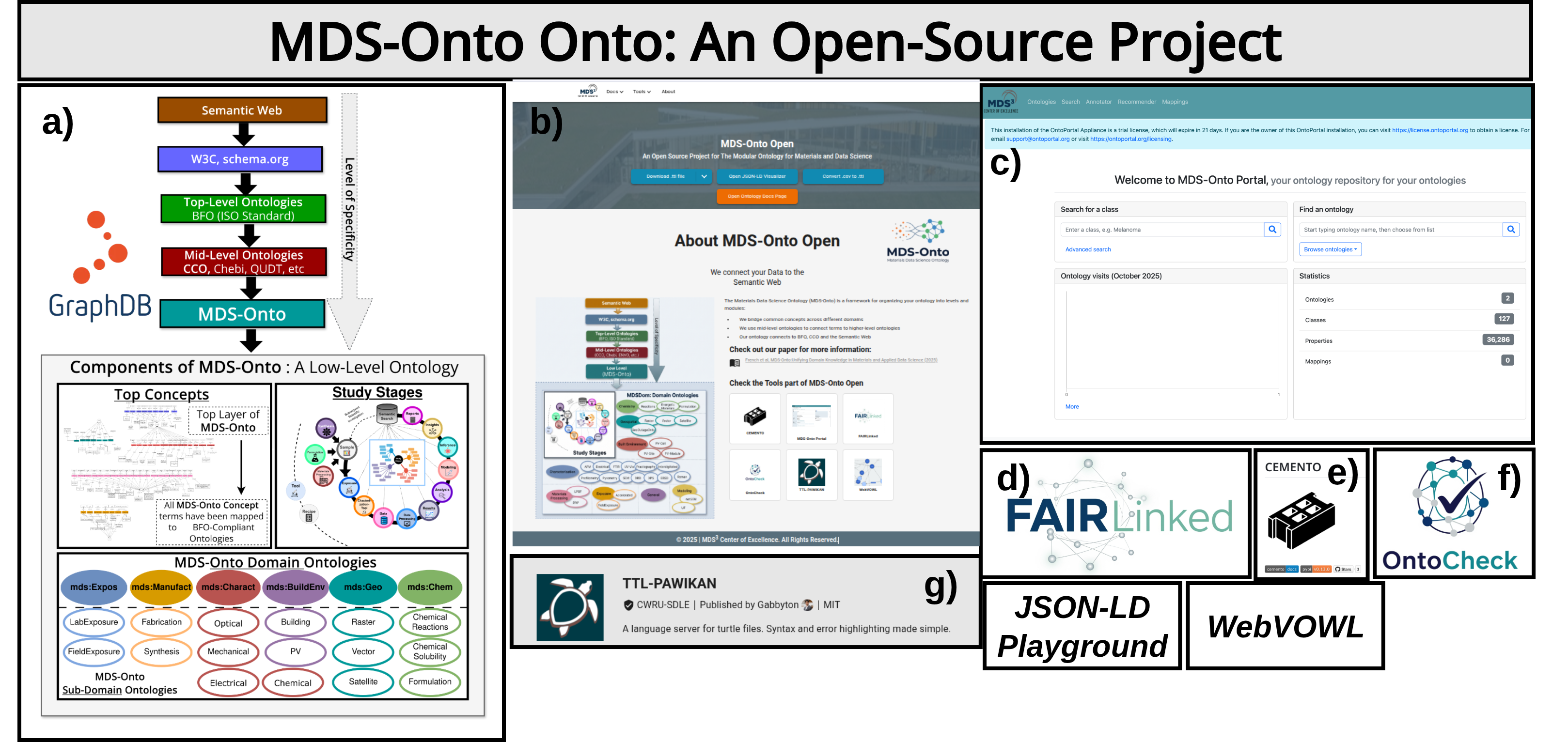}
        \caption{MDS-Onto Open Components: a) MDS-Onto Ontology and its components, b) MDS-Onto Open Website, a web portal for visualization and validation; c) MDS-Onto Portal, an ontology repository;  d)FAIRlinked, a Python package to create FAIR linked data; e)CEMENTO, a Python package to create interoperable ontologies; f)OntoCheck, a Python package for ontology validation and g) TTL-PAWIKAN, a \textit{.ttl} syntax checker. }
        \label{fig:MDS-Framework}
    \end{figure}

    \paragraph{MDS-Onto Ontology} 
        The MDS-Onto ontology is a low-level ontology developed for the domains of Materials Science and Data Science. 
        It has 5 overarching domains that are structured in a Taxonomy(MDSDom) Exposure, Characterization, Geospatial, Chemical Synthesis, and Built Environment.
        Within each domain of MDSDom, there are several subdomains that span a variety of fields, including, but not limited to, Photovoltaics, X-ray Diffraction, Microscopy, and Advanced Manufacturing. 
        MDS-Onto has over 2,000 classes , with the majority of the classes mapped to CCO or other existing MDS-Onto term.
     
\begin{figure}[ht!]
            \centering 
            \includegraphics[width=0.8\linewidth]{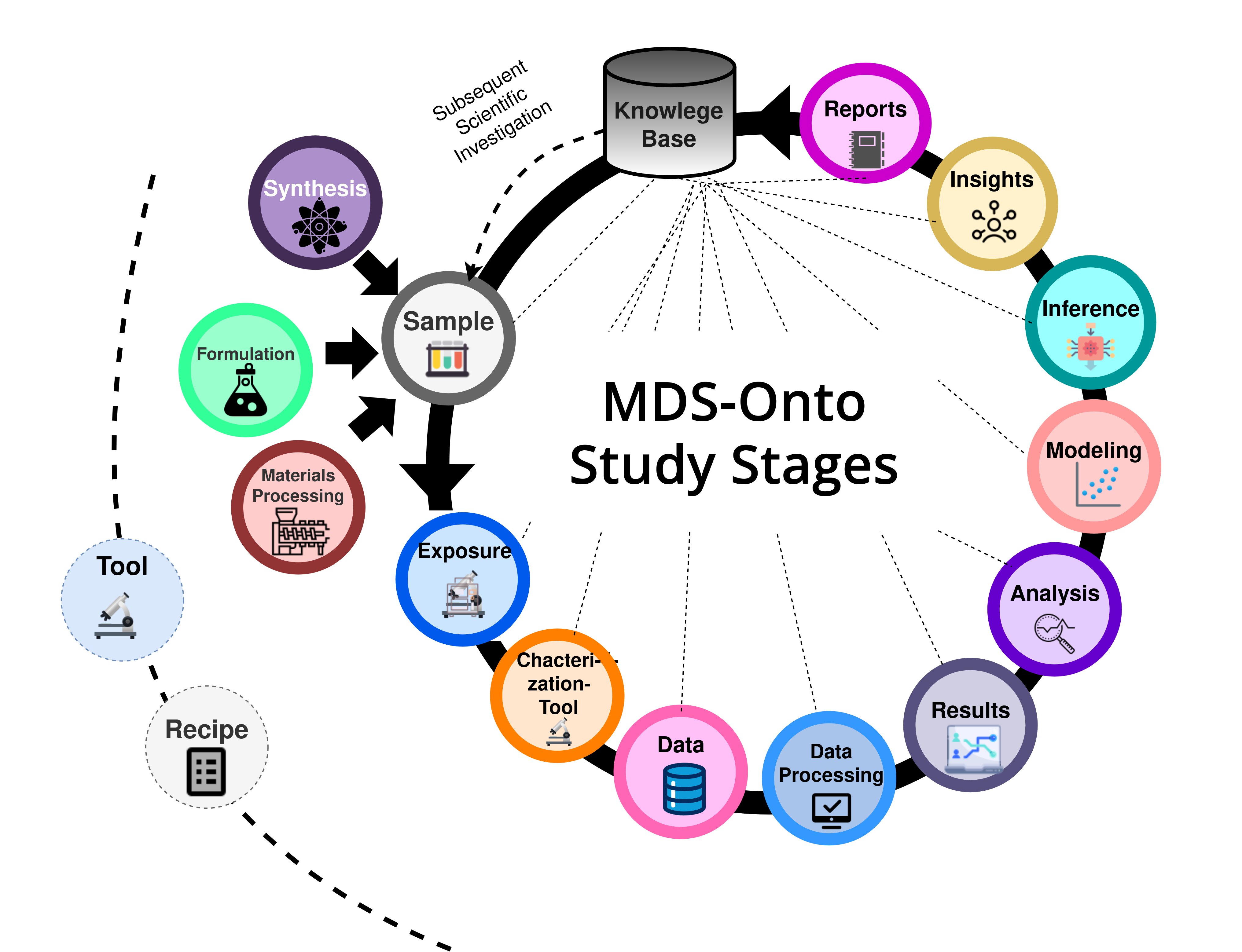}
            \label{fig:studystage}
        \end{figure}

        An important element of MDS-Onto Ontology is the concept of \textbf{Study Stages}, which are scientific ways to conceptualize classes and make ontologies more manageable. 
        They correspond to the temporal sequence of tasks performed from the beginning of a study to its completion. 
        The creation of a scientific study requires the execution of sequenced, defined steps within the research framework. 
        These steps (study stages), are characterized by unique associated (meta)data. 
        The variability in the quantity of these stages is governed by factors such as the specific scientific discipline and domain, the chosen methodologies, and the degree of integrative complexity. 
        Figure \ref{fig:studystage} illustrates some common study stages in scientific studies \cite{garijoSemanticWebISWC2026}. 

        The study stage ``sample", for example, captures all sample relevant information, including descriptive provenance data such as ownership, location, dates, identifiers, date collected and technical information, such as materials used, composition, lot number etc. 
       
    \paragraph{MDS-Onto Open Website}
        The MDS-Onto Open website \cite{vantranMDSOntoFindTheDocsModular2025} is a comprehensive portal for visualization, validation, and documentation. 
        The website contains resources for getting started and using the MDS-Onto tools, including tutorials and videos for each component. 
        The portal also includes interactive tools for visualizing and validating JSON-LD (JSON-LD Playground) and ontologies (WebVOWL). 
        Users can also download the most current version of MDS-Onto Ontology and access the MDS-Onto Ontology pyLODE page \cite{PylodeOWLOntology}, a human-readable HTML document that allows one to visualize the ontology components in a more user-friendly way. 
        
        \phantomsection
        \subparagraph{JSON-LD Playground}
            Linked data formats, such as JSON-LD, can be difficult for researchers to understand if they are unfamiliar with linked data and Semantic Web technologies. 
            To familiarize users with this format, a JSON-LD Playground page is hosted on the MDS-Onto Open Website. 
            Using this application, users can check for syntax errors, validate their JSON-LD files visualize the RDF graphs, learn about alternative serialization formats, and explore examples of JSON-LD data. 
            The page also includes resources to help users understand more about linked data and using JSON-LD in different programming languages. 
            
        \phantomsection
        \subparagraph{WebVOWL}
            OWL2 is an ontology language for the Semantic Web, created for knowledge representation, and can present a steep learning curve for newcomers\cite{pascalhitzlerOWL2Web2012}. 
            Assessing the qualities of ontologies visually, so as to understand their graph structure, is much easier than combing through complex OWL constructs, which is why a WebVOWL server for graph visualization is provided on the MDS-Onto Open Portal. 
            WebVOWL allows users to visually explore ontology elements, such as classes and properties, as well as full knowledge graphs with their results and instances\cite{negroalessandroKnowledgeGraphsLLMs2025,frakesGeoOutageKGMultimodalGeospatiotemporal2026}. 
            WebVOWL was developed in 2018 by Wiens et al., and we have updated the code to address the Apache Log4j Vulnerability \cite{ApacheLog4jVulnerability2022} and other cybersecurity issues in WebVOWL version 1.1.7, and released WebVOWL 1.2 for which the WebVOWL Javascript and OWL2VOWL Java code is available at our CWRU-SDLE GitHub\cite{vitaliswiensWebVOWLEditorDeviceIndependent2018,ApacheLog4jVulnerability2022,CWRUSDLEGitHub2026}
            When users open an ontology in WebVOWL, classes and properties are color-coded, with classes represented as graph nodes connected to each other by graph edges, which denote the relationships between classes. 
            Visualization of other OWL constructs is also displayed, including disjoint classes and unions. 
            If inconsistencies exist (e.g., cycles), users can catch them more quickly compared to inspecting the ontology files directly. 
    
    \paragraph{MDS-Onto Portal}    
        The MDS-Onto Portal is an ontology repository dedicated to the MDS-Onto Ontology, in which other ontologies can be uploaded for comparative study. 
        It serves as a specialized deployment built on the OntoPortal Virtual Appliance software stack \cite{jonquetOntologyRepositoriesSemantic2023} (a wider adoption of the NCBO BioPortal platform)\cite{vendettiBioPortalOpenCommunity2025}. 
        The portal provides a user-friendly interface, a library for ontologies, and a RESTful API services for programmatic queries. 
        Previously, users were required to directly modify local MDS-Onto \texttt{.ttl} files to add new terms or classes, presenting a significant challenge for those with limited experience. 
        With the MDS-Onto Portal, users can now interact with MDS-Onto through a dynamic community-maintained ontology repository, where they can propose new terms via the web interface or API endpoint. 
        This transition aims to enhance user feedback and contribution by streamlining the addition of new terms to MDS-Onto. 
            
    \paragraph{CEMENTO} 
        CEMENTO \cite{pononCEMENTOCentralizedEntity2024} is a Python package developed for ontology creation based on XML diagrams (drawio)\cite{drawio}. 
        When designing ontologies, users typically start with a schema diagram of their domain and/or a data model to organize ideas and hierarchical concepts. 
        CEMENTO takes advantage of these existing diagrams to create ontologies with interoperable terms. 
        By default, CEMENTO uses CCO, BFO, BFO-compliant ontologies, and W3C vocabularies (SKOS, Rdfs) as references, which facilitates and streamlines term mapping. 
        For instance, users are not required to manually define all superclasses of MDS terms, as CEMENTO automatically identifies them based on MDS-CCO or MDS-Onto Concept connections. 
        CEMENTO allows users to read and write ontology files in different serialization formats, including RDF/XML, JSON-LD, N-Triples, Turtle, and Notation-3. 
        It can also generate XML and draw diagrams based on an ontology file given as input\cite{drawio}.  

    \paragraph{TTL-PAWIKAN}
        PAWIKAN (Parsing and Writing Intelligent Knowledge Assertion Notations) is a VSCodium extension available at the Open VSX Registry\cite{TTLPAWIKANOpenVSX}, that enables syntax highlighting and error checks while editing \texttt{.ttl} files. 
        PAWIKAN allows users to find common errors, such as undeclared prefixes, misspelled terms, or incorrect triple declarations.
        
    \paragraph{OntoCheck} 
        OntoCheck \cite{OntoCheckPackageAssessing} is an open-source Python package that unifies domain-agnostic structural assessment with a novel query-driven evaluation methodology, supporting both developers in identifying ontological gaps and domain scientists in assessing fitness for use without requiring deep expertise in formal knowledge representation. Although linked data and FAIR data assessment methods exist \cite{FAIRAssessmentToolsa}, the field lacks widely accepted ontology-specific standards, and many current frameworks are incomplete or poorly maintained. OntoCheck addresses this gap by integrating 17 task-agnostic metrics spanning labeling quality, structural integrity, accessibility compliance, and naming conventions with a task-based assessment mode that measures vocabulary coverage and utilization density directly against SPARQL competency questions derived from natural language. It introduces both a command-line interface and a Python API for integration into automated workflows, supports user-defined metrics and domain-specific question sets through an extensible architecture, and produces structured evaluation summaries for clear interpretation. Through ongoing metric development and an emphasis on community feedback, OntoCheck aims to support future standardization efforts in ontology assessment. 
          
    \paragraph{FAIRlinked} 
        FAIRlinked \cite{vand.tranFAIRLinkedTransformResearch2025} is a Python package for the creation of linked data (JSON-LD) and RDF Triples from (meta)dataframes (\texttt{.csv} and  \texttt{.parquet}) with ontology terms corresponding to MDS-Onto. 
        FAIRlinked defines file names and keys that allow the resulting JSON-LD and RDF files to be findable, accessible, and reusable. 
        It takes a \texttt{.csv} or a dataframe, corresponding to the user data/metadata and identifies mappings and corresponding labels to MDS-Onto, producing linked data with parseable and identifiable file names. 
        The output file includes both the user-defined variables and the corresponding MDS-Onto term as provided.  
    
        The package is divided into three sub-packages: Interface MDS, RDF Table Conversion, and RDF Data Cube \cite{RDFDataCube} Workflow. 
        Each of these serves a different purpose in the FAIRification process and is exposed to users through a command-line interface.

        \phantomsection
        \subparagraph{Finding terms in MDS-Onto}
            MDS-Onto contains more than 1,600 terms that come from various domains, experimental tools, and methods. 
            FAIRlinked makes finding terms relevant to an experimental task by providing a suite of functions that allow users to interface with MDS-Onto. 
            For example, consider a user who designed an experiment that consists of two components: accelerated exposure and sample characterization. 
            There are several information subunits that must be FAIRified: metadata about the sample, exposure instrument specification and settings, and characterization specification and settings. 
            The study stages for these experiments are ``Sample'', ``Tool'', and ``Recipe'' and the domains are ``Characterization'' and ``Exposure''. 
            With $Interface \; MDS$, users can filter through MDS-Onto and select only terms relevant to these study stages. 
            FAIRlinked also allows users to search for terms by domains and subdomains.  
            
        \phantomsection   
        \subparagraph{Serialization and deserialization of JSON-LDs}
            The RDF Table Conversion subpackage helps users convert data stored in dataframes into JSON-LDs by mapping terms and labels present in the dataframe to the appropriate terms in MDS-Onto.  
            This is done by comparing the column labels in the dataframe with the alternative labels in   
            If a label matches an MDS-Onto term, then the information about that term will be pulled into the JSON-LD, thus enriching the data and allowing for better interoperability. 
           
            Additionally, the command line interface in FAIRlinked also allows users to search for units in the QUDT ontology \cite{jackhodgesQuantityUnitsDimensions2025} based on what kind of physical quantitative variables they are working with. 
            We also have enabled the use of the RDF Data Cube Workflow, which is an alternative method of serializing data that uses the RDF Data Cube vocabulary \cite{RDFDataCube}. 
            Thi method is most suitable for users working with high-dimensional data who wish to create compact linked data that can be easily queried. 
        
    \subsection*{The Workflow of MDS-Onto Open} 
        
\begin{figure}[ht!]
                \centering
                \includegraphics[width=0.9\linewidth]{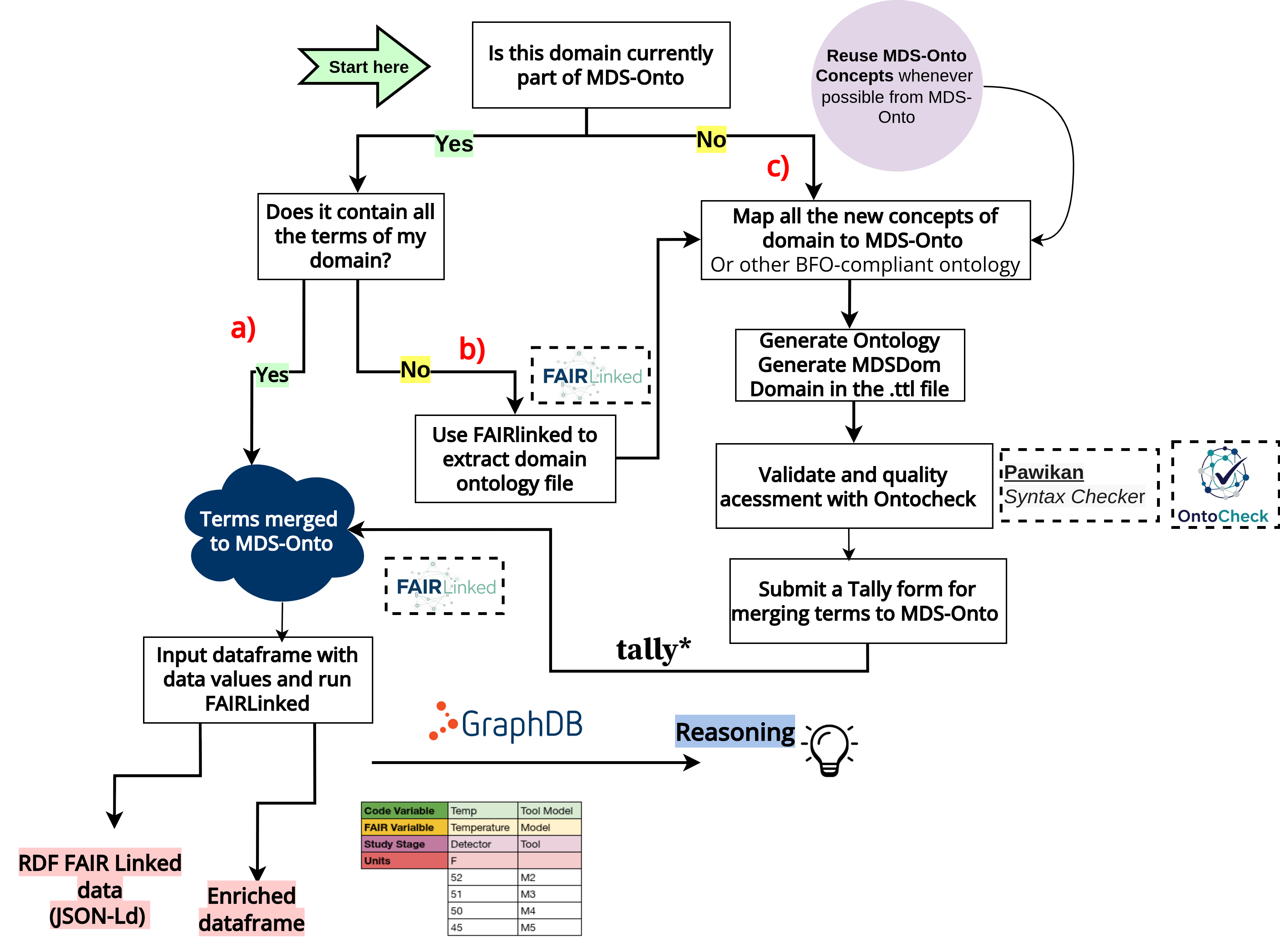}
                \caption{MDS-Onto Workflow. New users will enrich and create new ontologies. Once ontologies have been created and merged to MDS-Onto via  a submission form, their data can be read to FAIRLinked to create FAIR linked data and interoperable dataframes.}
                \label{fig:workflow}
            \end{figure}

        The process of creating FAIR linked data with interoperable terms using MDS-Onto Open Tools across new and existing domains is described in Figure \ref{fig:workflow}. 
        New users joining the MDS-Onto effort start by using the MDS-Onto PyLODE page (accessible via MDS-Onto Website) to search for their domain's existing ontologies. 
        If an ontology for their domain is found, they should verify if it covers all relevant concepts and variables in their data, including any alternative labels. 
        Figure \ref{fig:workflow} illustrates different case-scenarios for a new user starting to use the MDS-Onto Framework and its tools.

        \subparagraph{\textbf{a)} 
            User's domain \textbf{exists} in MDS-Onto and contains all the user's terms}
            If the domain containing all user terms exists, users can read their dataframes directly with FAIRlinked. 
            This process will generate two outputs: 1) an interoperable dataframe, where the user's defined variable name (typically a "code variable" name), the units, study stage and the FAIR equivalent (FAIR variable name), which is the corresponding term of MDS-Onto are created as headings as illustrated in the Figure.  
            2) JSON-LD populated with the data and results (thereby creating a knowledge graph) capturing the same information as the dataframe, but in a linked-data format. 
            The JSON-LDs can be used for data analysis, modeling, and/or directly loaded in an RDF triplestore graph database, such as Ontotext's GraphDB\cite{bishopOWLIMFamilyScalable2011,Alexiev_2017,ontotextGraphDBGraphDB1122025,buchmannKnowledgeGraphsScholarly2025}, as a knowledge graph for semantic reasoning, as will be illustrated in the case study. 
            
        \subparagraph{\textbf{b)}
            The user domain exists in MDS-Onto but does not contain all the needed terms}
            If the domain of interest exists in the MDS-Onto Ontology but does not contain all variables in the user's domain, users can load a similar domain from MDS-Onto by using FAIRlinked to extract domain ontologies, add the new terms and map them to other MDS-Onto terms, CCO or other BFO-compliant ontology and submit a Tally form available in the website. 
            In the form users can submit new terms, request modifications and ajustment of existing terms. Along with the \texttt{.ttl} file they will also submit an Ontocheck report to ensure the terms follow MDS-Onto design rules. 
            Once they have been merged, users can read their data files as \texttt{.csv} or dataframes and use FAIRlinked to generate the output described in \textbf{a)}.

        \subparagraph{\textbf{c)} User's domain \textbf{does not} exist in MDS-Onto}
            If a domain or subdomain does not exist in MDS-Onto, users should create their ontology files with CEMENTO (or other ontology creation tools). 
            When creating and defining new terms, they should be mapped to the MDS-Onto as subclasses, CCO or a BFO compliant-ontology. 
        
            Even though we highly recommend that MDS-Onto be mapped to the MDS-Onto  for better uniformity, our framework is designed to be flexible and allow mappings to other BFO-compliant ontologies. 
            If the user has some previous knowledge on ontologies, they can map their terms directly to mid- or top-level ontologies. 
            As we use BFO as the common ground of the terms mapping, even if the intermediate mapping layer might diverge(for example, ChEBI, PMDco),they all map to the same top-level ontology, making them interoperable. 
 
            Before creating net terms, users should prioritize checking the existing  MDS-Onto Ontology classes. 
            A term that may not be present in one specific domain's ontology could already exist within another and should be reused. 
            Terms can be verified using the MDS-Onto pyLODE page (accessible through the MDS-Onto Open Webpage) or the MDS-Onto Portal. 
            
            To merge with MDS-Onto, the new and enriched ontology should contain the study stage and domain, subdomains, proper syntax, and mappings to BFO-compliant ontologies. 
            In order to check the syntax, the new ontologies will be loaded on PAWIKAN\cite{TTLPAWIKANOpenVSX}. 
            Once the ontologies have been validated, they will be assessed for compliance with MDS-Onto with OntoCheck, which will ensure that the new ontology meets the quality, compliance, and usability requirements. 
            Once the ontology has been validated, users can submit a Tally submission form along with the Ontocheck report to request merging to MDS-Onto Ontology (as previously introduced). 
            
            Once the ontology has been integrated, it can be used with FAIRlinked as in steps \textbf{a)} and \textbf{b)}.

\section*{Discussion: Application of the MDS-Onto Open in Scientific Studies}

    \subsection*{Creation of FAIR Data in a Formulated Suspension Study}
        
        In this case study, we apply MDS-Onto Open to a project focused on the formulation and characterization of defects in dried films produced by doctor blade coating of silica–polyvinyl alcohol (PVA) aqueous suspensions\cite{patilDoctorBladePromising2023}. 
        
        Coatings are an ubiquitous technology used in various applications, from consumer products to pharmaceuticals, providing surfaces with greater functionality, including durability, protection, and aesthetic enhancement \cite{holten2007protective,ulaeto2017developments,akafuah2016evolution,olajire2018recent}. 
        Previous work has demonstrated a complex interplay among the multi-component fluid formulation, the resulting defect formation during application, and the ultimate coating performance \cite{frankn.jonesFilmDefects2017,issa2024impact,singh2007cracking,koga2019packing}. 
        The scientific objective is to establish the fundamental relationships that govern how formulation choices (e.g. nanoparticle and polymer composition, physical properties) and processing conditions jointly determine the suspension rheology and defect morphology of the resulting dried films. 
        
        \paragraph{Experimental Procedure}    
            In this work, Ludox HS-40 colloidal silica nanoparticle suspension and polyvinyl alcohol (PVA) (molecular weight 13 $kDa$) were used as a model system\cite{coenenSynthesisGrowthColloidal1988}. 
            Both chemicals were purchased from Sigma Aldrich and used as received. 
            Aqueous Ludox suspensions of the desired concentrations were prepared and subsequently mixed with aqueous PVA solution to obtain silica–PVA suspensions of the target compositions. 
            Two sets of solutions were prepared: 50 wt \% silica-1 wt \% PVA and 47 wt \% silica-1 wt \% PVA. 
            After preparing the formulation, each mixture was stirred for 30 minutes and then subjected to bath sonication for another 30 minutes. 
            A portion of each prepared suspension was used to measure its bulk rheological properties, while the remaining volume was utilized for doctor blade-coating experiments. 
            
            Flow sweep rheological measurements were performed using an Anton Paar MCR 702e Space rheometer equipped with a serrated 25-$mm$ parallel-plate geometry (PP25/S) and a P-PTD200 temperature control unit. 
            All experiments were conducted at 25 $^\circ$C with a fixed plate gap of 0.3 $mm$, and data was collected using RheoCompass™ v1.33.491. 
            Each sample was subjected to a three-stage flow protocol. 
            First, a pre-shear interval was applied at a constant shear rate of 10 $s^{-1}$ for 60 $s$ to homogenize the sample history. 
            This was followed by a rest interval of 60 $s$ to allow structural recovery. 
            Finally, a logarithmic shear-rate sweep was performed from 0.01 $s^{-1}$ to 1000 $s^{-1}$ (51 logarithmic points, 10 $s$ per point; total duration 510 $s$) to obtain the shear-dependent viscosity profile. 
                    
            Blade-coating experiments were performed on plasma-treated, cleaned microscopic glass slides as substrates, using the film applicator and casting knife (both from BYK Instruments). 
            A uniform film was produced by dispensing 2-3 $ml$ of the silica–PVA suspension and drawing the applicator at 25 $mm$ $s^{-1}$ with blade gaps of 5 mils (127 $\mu$m), 10 mils (254 $\mu$m), 15 mils (381 $\mu$m), and 25 mils (635 $\mu$m), corresponding to shear rates of 200 $s^{-1}$, 98  v  $s^{-1}$, 67 $s^{-1}$, and 40 $s^{-1}$, respectively. 
            The coated films were allowed to dry under ambient conditions for 24 hours to ensure complete solvent evaporation. 
                    
            After the films were fully dried, we acquired optical images of the resulting crack patterns. 
            Using an Olympus IX-73 inverted microscope with a 4X objective and Thorlabs camera (Kiralux CS505CU), we acquired approximately 30 images from each coated sample. 
            The images were then analyzed using a custom image-processing algorithm to quantify key cracking characteristics, such as crack width and crack-island area. 
            The width of the crack is defined as the minimum separation between the two opposing faces of a crack, measured along a line locally normal to the trajectory of the crack. 
            The crack island area refers to the enclosed area of an isolated fragment (or island) of the film that is bounded by cracks. 
                    
            The dataset, including data and metadata at different steps, was compiled from different sources, including \texttt{.csv} files, Excel spreadsheets, Google Docs, lab notebooks, and instrument software. 
                      
        \paragraph{Data Structure and Organization}
            The formulation data were stored in a spreadsheet where the samples were divided by the date they were formulated, and the sample name was given by the particle concentration and the polymer concentration. 
            The formulation data consisted of the nanoparticle used, the material code from their live chemical inventory, the particle concentration, the solvent concentration, the polymer used, the material code, and the polymer concentration. 
            The same spreadsheet contained the processing conditions data, the hyperlinks for the measurements, and the hyperlinks for the exploratory analysis. 
                        
            The data from the processing conditions contained repeats, which are the times the same blade gap was used for the blade coating process. 
            It specifies the substrate that was coated, the blade gap, the blade speed, and the shear rate. 
            The measurement data had three columns, including rheology, rheometer protocol, and microscopy, and all had different hyperlinks that led to different documents. 
            For rheology, the hyperlink led to a spreadsheet with the shear rate and viscosity for each sample. 
            For the rheometer protocol, the hyperlink led to a document that contains the flow sweep rheology protocol followed for the sample. 
            For microscopy, the links led to a folder with the images taken with the microscope and two spreadsheets, one containing the mean crack width and the standard deviation of the crack width per image, and the second folder contained the island area number, which had the number of islands, the average area, and the standard deviation. 
            The exploratory analysis data had two columns for image processing: the first column containing the crack width summary spreadsheet and the second column containing the island area number spreadsheet; both are mentioned in the measurements data. 
            
\begin{figure}[ht!]
                \centering
                \includegraphics[width=0.7\linewidth]{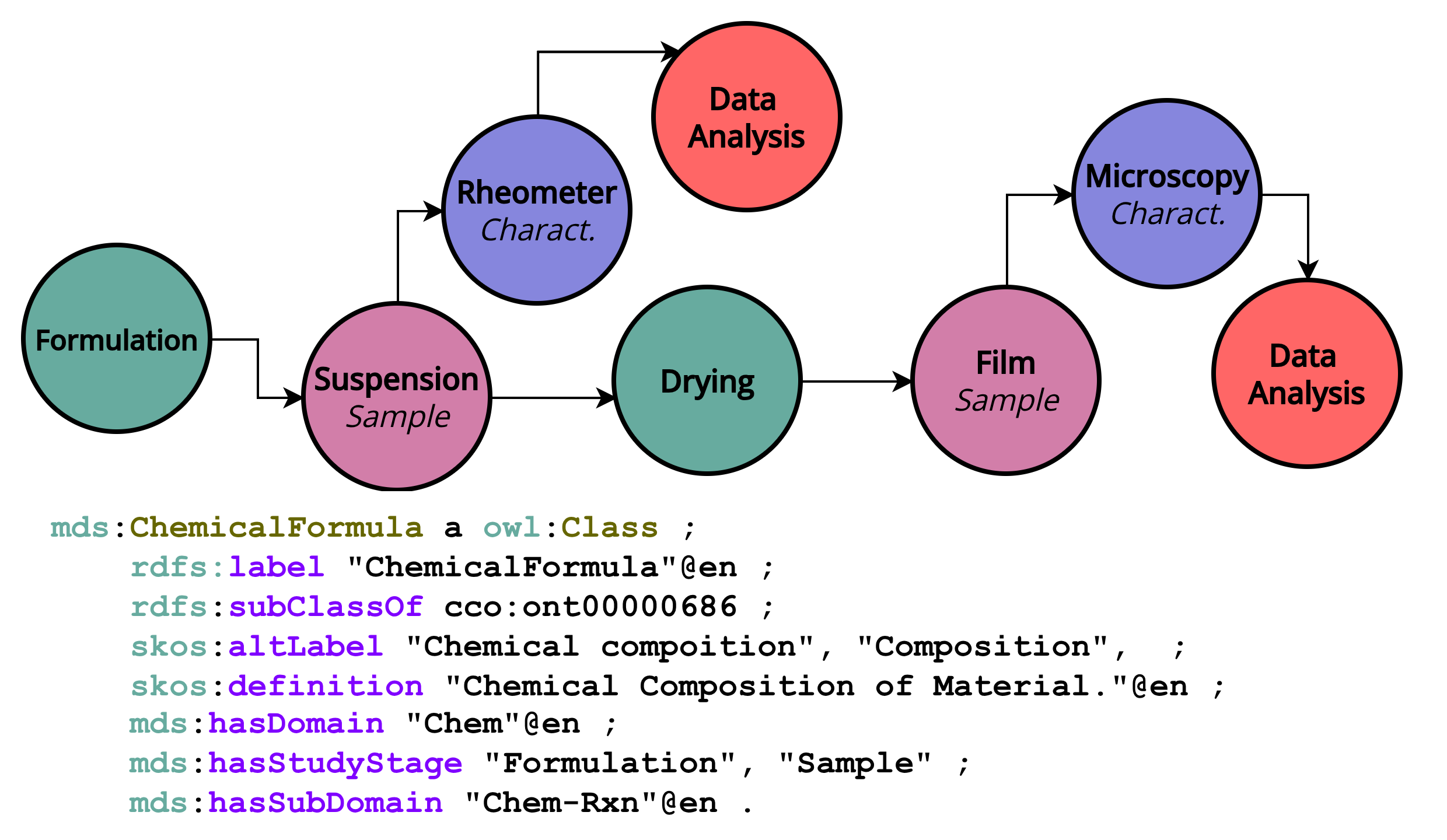}
                \caption{Stages in Formulated Suspension and Coating Study. Initial liquid suspensions were formulated and subjected to rheological characterization. Post-drying, the resulting films were analyzed via optical microscopy. The lower panel displays a representative formulation ontology term; all ontological concepts were standardized according to defined properties. }
                \label{fig:dreami}
            \end{figure}

            In this example, there are several steps where each stage has data and metadata associated with a study stage. 
            Although samples and films contain metadata about the materials, the metadata was saved as JSON-LDs for formulation and drying of the experimental protocols. 
            In the characterizations (rheology and microscopy), tools, recipe, and results, there are independent JSON-LDs that are linked by the sample. 
            Figure \ref{fig:dreami} illustrates the study steps used. 
            An example of a variable part of formulation is shown. 
            The same organizational convention is adopted for all the variables in this study, where all the data and metadata were converted into JSON-LDs. 
                    
    \subsection*{Semantic Data Management for Degradation Studies of Acrylic Polymers}

        Polymethylmethacrylate (PMMA), commonly known as acrylic, is among the most widely used polymers today, with applications spanning numerous fields. 
        In a previous study\cite{Aung_2023}, we investigated the degradation of various PMMA formulations under accelerated exposure conditions to evaluate their comparative performance.

        Herein, we employ the MDS-Onto Open framework to showcase an end-to-end pipeline, where (meta)data with different formats and variable conventions is consolidated and transformed into FAIR linked data to construct the PMMA knowledge graph(PMMA-KG). 
        PMMA-KG is used in GraphDB,  a semantic graph database, to infer statements and facts from the study. 
  
\begin{figure}[ht!]
                \centering
                \includegraphics[width=0.7\linewidth]{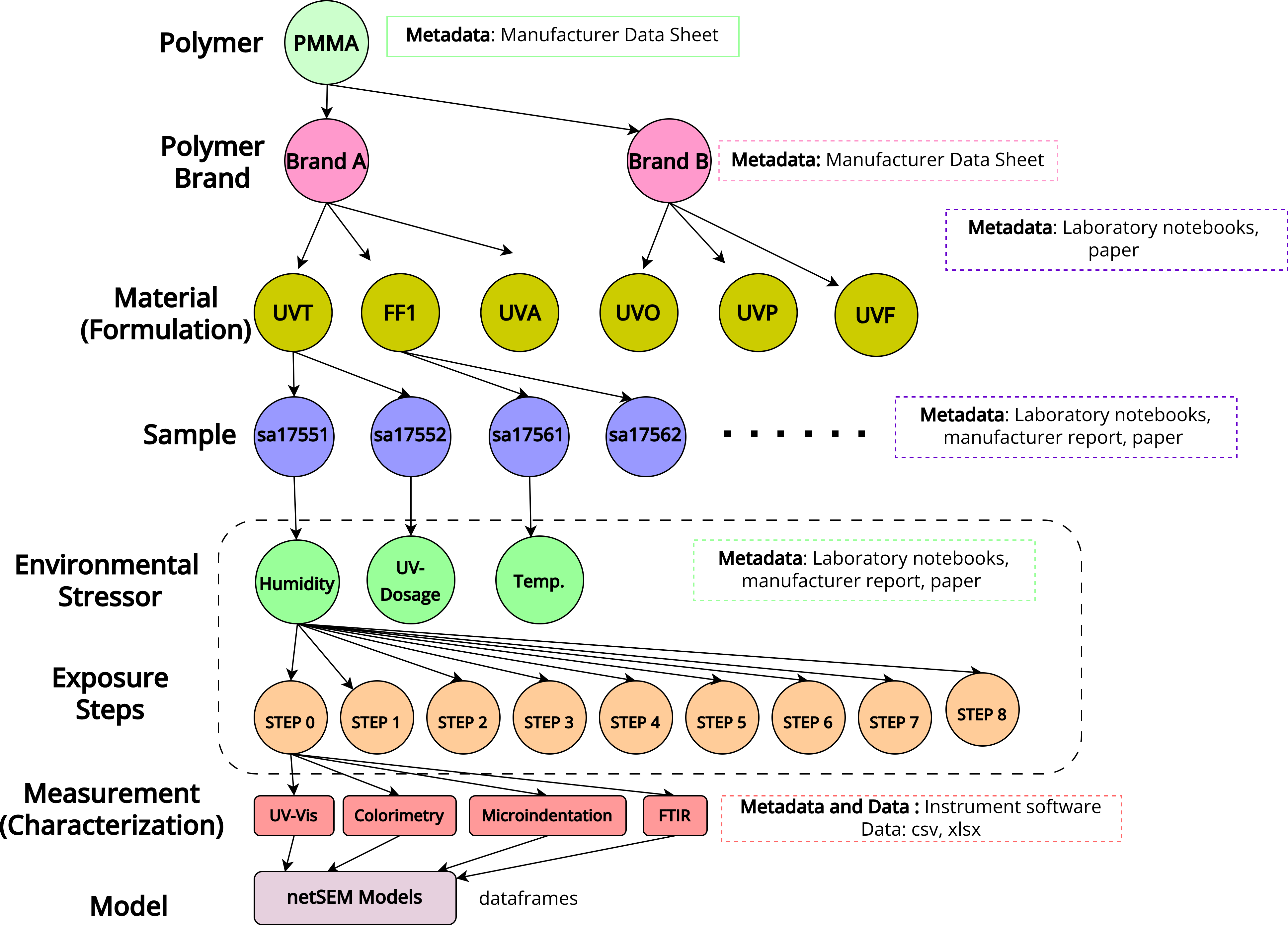}
                \caption{Summary of the PMMA study in the MDS-Onto Framework. Six PMMA formulations were exposed to three different accelerated conditions for a total of 22,500 hours over 8 exposure steps. Samples were characterized at the end of each exposure step.}
                \label{fig:degradation}
            \end{figure}

    Figure \ref{fig:degradation} illustrates all the steps involved in this study and where metadata is mainly found.
    
        Six commercial PMMA formulations --- UV-absorbing (UVA), UV-filtering (UVF), general purpose (UVO and UVP), multi-purpose (FF1), and UV-transparent (UVT) --- were exposed stepwise to three exposure conditions incorporating known environmental stressors: temperature, humidity, and UV dosage. 
        Stepwise exposure indicates that samples were characterized optically, mechanically, and spectrally initially (their baseline properties) and at the end of each exposure step, with one sample retained per step to preserve the exposure history as a retained sample library. 
        A total of 144 samples were exposed for a cumulative 22,500 hours over 8 exposure steps throughout the study.
        Optical characterization was performed using a colorimeter to measure yellowness index (YI) and haze percentage. 
        Mechanical characterization, conducted at steps 0 and 8, measured the Young's modulus and Vickers' hardness via micro-indentation. 
        Spectral characterization, including attenuated total reflectance Fourier-transform infrared spectroscopy (ATR-FTIR) and UV-Vis spectroscopy, was performed to quantify the carbonyl peak and the induced absorbance to dosage (IAD), respectively\cite{m.p.murrayDurabilityAcrylicStress2012,murray_photodegradation_2012}.

        The exposure and characterization data of the sample were modeled using network structural equation modeling (netSEM), which is a network statistical analysis approach that constructs pathway models to explore the relationships between variables within a stressor-mechanism-response framework ($<S|M|R>$) \cite{Huang_etal_2026}.
 
        Two main principles lie at the core of netSEM analysis: the Markovian principle and the multiple regression principle. 
        The Markovian principle determines relationships between variable pairs based on Markov process assumptions, where the current state (predictor) is sufficient to determine future outcomes (response)\cite{bruckmanStatisticalDomainAnalytics2013}.
        Using this principle, an inferential model can be constructed to identify the relationships between variables and establish degradation pathways. 
        The degradation pathways established with this principle can also be rank-ordered to identify the most probable degradation pathway. 
        The degradation pathways are first ordered by the length of the pathway and then by the lowest adjusted R-squared value in the pathway. 
        The multiple regression principle extends the modeling approach by considering multiple predictors to determine response variable values, leveraging the pair-wise relationship established through the Markovian principle. 
        This principle is particularly useful for characterizing system-level degradation processes, predicting lifetime performance and for producing a quantitative service life prediction model\cite{frenchNetworkModelsActive2022}. 

        \paragraph{Data Structure and Organization}

            The raw characterization data for the samples at the end of each exposure step was saved as \texttt{.csv} files. 
            For colorimetry and micro-indentation measurements, the results were separated by the day of the characterization. 
            The \texttt{.csv} files for the remaining characterization methods were saved separately for each sample. 
            Raw measurement data was processed for degradation mechanism metrics and integrated with metadata, such as sampleID, exposure method, and material(formulation), and saved as a final dataframe. 
            The final processed dataframe was saved as a \texttt{.parquet} file that can be easily processed in the MDS-Onto framework and modeled with netSEM.
            All metadata in different study stages were found in laboratory notebooks, papers, instrument software, and manufacturer technical reports. 
               
\begin{figure}[!ht]
                \centering
                \includegraphics[width=\linewidth]{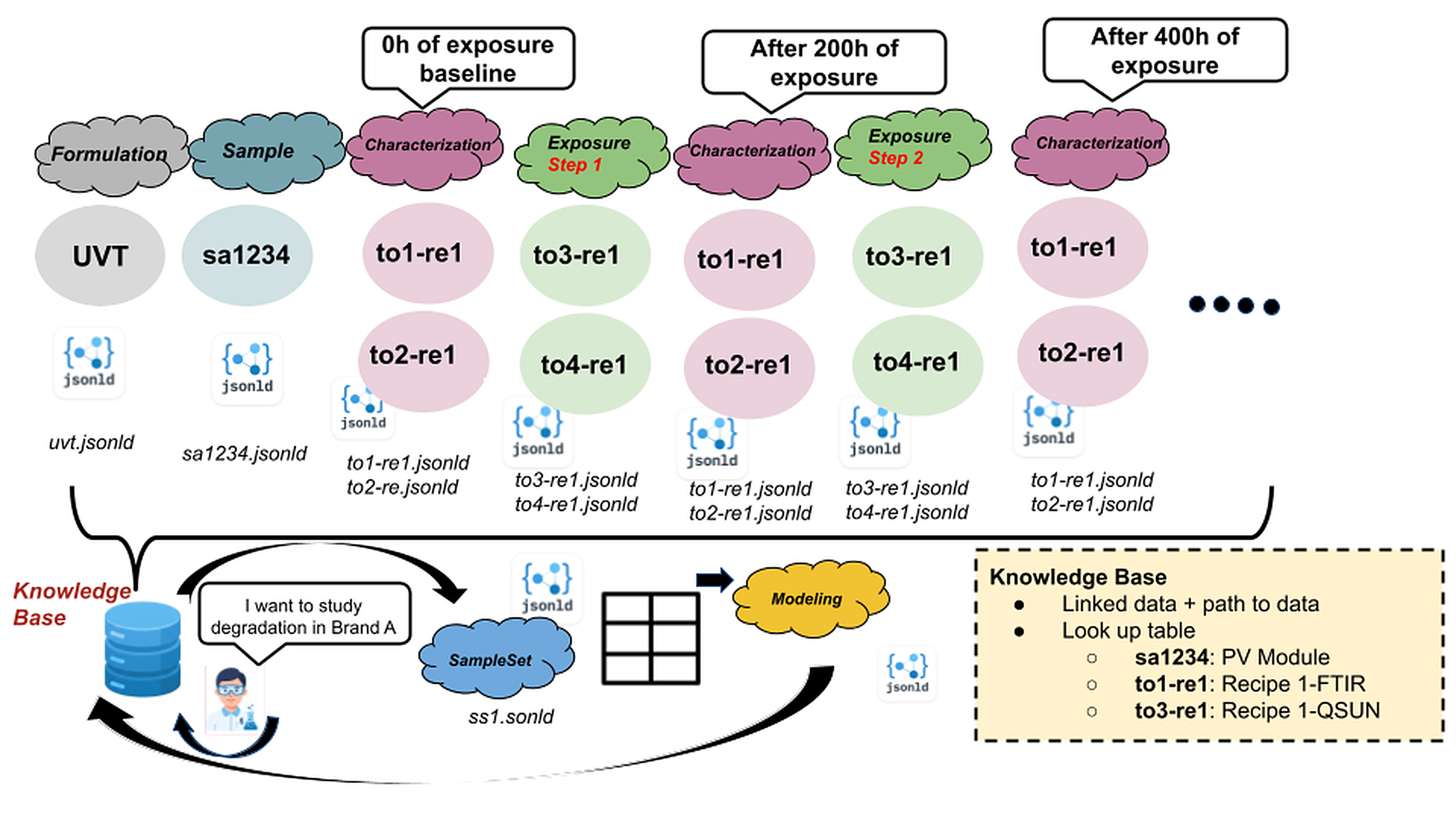}
                \caption{Overview of the PMMA scientific workflow. Metadata and contextual information generated at each stage of the study are structured as JSON-LD to construct a unified knowledge base. When investigating a specific domain or subset of data, researchers query this knowledge base to develop analytical models based on subsets of data.}
                
                \label{fig:pmma-workflow}
            \end{figure}

            Following the methodology outlined in the previous sections, several sub-ontologies corresponding to different study stages were created: sample, exposure tools and recipe, characterization tools and recipe, results and modeling. 
            Using FAIRlinked, we generated JSON-LDs for each study stage, capturing all relevant metadata throughout the experimental workflow. 
            Individual JSON-LD records were generated for each row across three core dataframes: formulation and sample metadata (Dataframe 1), exposure parameters and results (Dataframe 2), and netSEM modeling (Dataframe 3). 
            All generated jsonldwere then imported into a knowledge base that allowed researchers to query the interconnected dataset. Figure \ref{fig:pmma-workflow} illustrate the workflow. 

            These files were interlinked through unique identifiers, facilitating data integration across the study. 
            
        \paragraph{Semantic Reasoning with GraphDB}   
        
            GraphDB \cite{ontotextGraphDBGraphDB1122025} is a robust, scalable, and highly efficient graph database compliant with W3C, RDF, and SPARQL standards.
            It is optimized to build large-scale knowledge graphs, with billions of RDF triples, and perform real-time semantic reasoning, allowing users to extract new semantic statements from existing knowledge. 
            
            The PMMA KG was built from this degradation study using MDS-Onto as the semantic model.
            The JSON-LDs were uploaded to GraphDB and integrated to form a cohesive network: 
            \begin{itemize}
                \item Each formulation(material) is linked to its corresponding samples that were exposed to different environmental stressors (UV-Dosage, temperature, and humidity).
                \item Each sample has a comprehensive set of measurement data obtained from  characterizations (combining optical, mechanical, and spectral) at different exposure steps that are aggregated to create a unique netSEM model for each formulation. 
                \item Each model therefore represents the degradation of a material under an environmental stressor( temperature, humidity, and UV dosage) for its entire exposure life, from step 0 to step 8. 
            \end{itemize}
            
            To streamline data processing, we merged the formulation, exposure, and sample metadata into a single data frame, as relatively low volume metadata was recorded during each individual step. 
            We then used this table, alongside a dataframe with results and netSEM models, to generate the JSON-LD  files. 
       
            Across all netSEM models, UVA dose is used as the main predictor and additional predictors are derived from characterization metrics, specifically inducible absorption dose (IAD) from UV-Vis and Maximum Intensity Carbonyl from FTIR. 
            IAD is one of the metrics used to track the bleaching of additives or changes in the fundamental absorption edge that indicate degradation byproducts in the polymer matrix. 
            The response variables are represented by degradation indicators, the yellowness index (YI), which represents the discoloration of materials as they undergo degradation. 
            The netSEM model fits nine distinct statistical models following a Markovian process to identify the best equation describing the pairwise interaction between variables. 
            The performance of the model is evaluated using a series of statistical metrics, including adjusted $R^2$, p-values, and F-statistics, with only the optimal model retained.

            The tools and recipes ontologies for all the characterization and exposure chambers were also created. 
            These files primarily serve data organization purposes and are not optimized for automated semantic reasoning and therefore are not included in this workflow for simplification. 
            All files were subsequently ingested into GraphDB to populate the PMMA knowledge graph repository.

    Using PMMA KG, we can formulate SPARQL queries to address targeted questions(competency questions) about the data. 
  From example:

    \begin{enumerate}
        \item Which formulation (antioxidant, UV stabilizer, UV absorber) has the highest mean yellowness at the end of exposure?
        \item Does humid or dry leads to higher degradation rates at the end of exposure?
    \end{enumerate}

\begin{figure}[!ht]
                \centering
                \includegraphics[width=\linewidth]{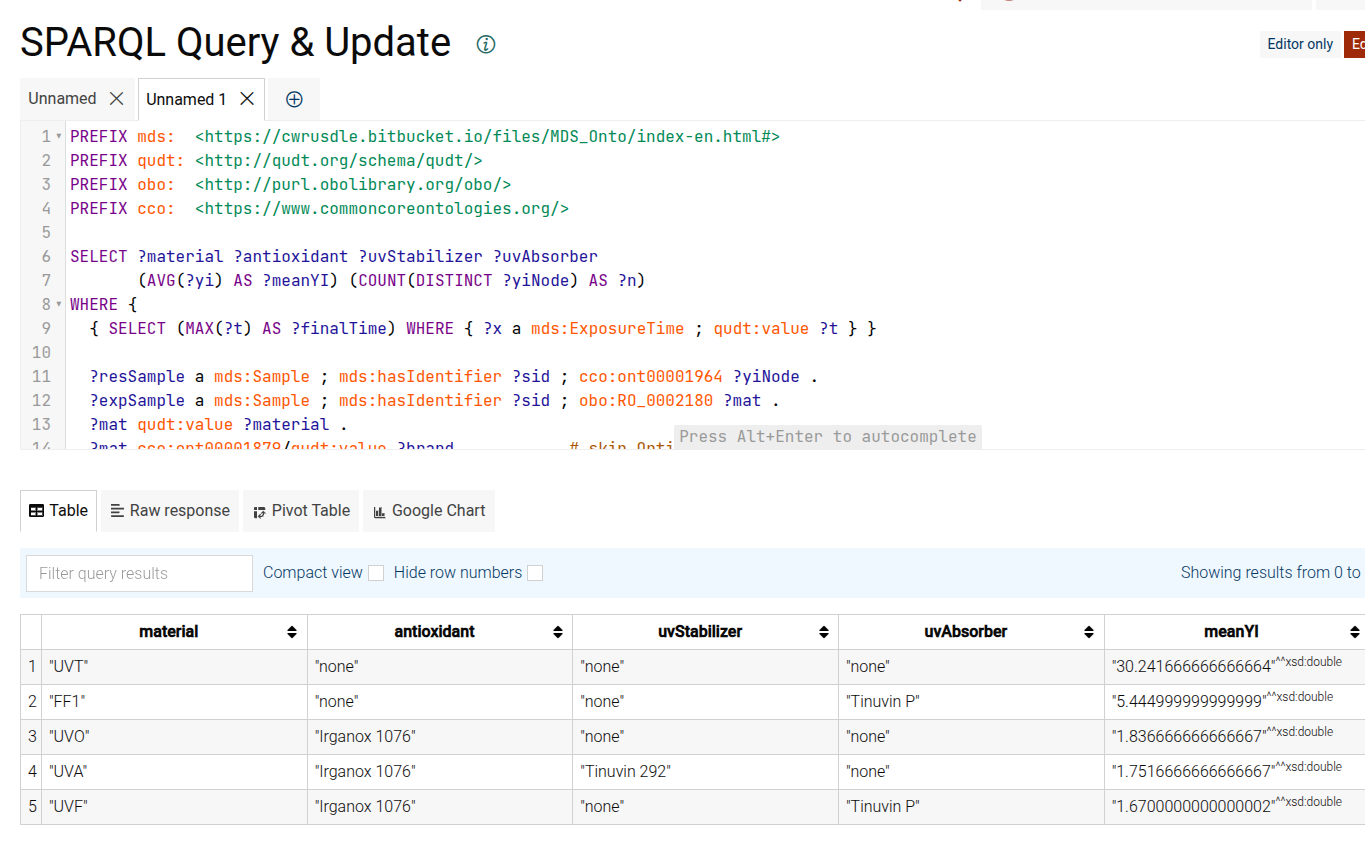}
                \caption{SPARQL query and response to the question "Which formulation (antioxidant, UV stabilizer, UV absorber) has the highest mean yellowness at the end of exposure?" }
                \label{fig:query}
            \end{figure}

    Figure \ref{fig:query} illustrates the example of SPARQL queries to answer Question 1. 
    With a simple query we can quickly identify the formulation UVT composition which does not contain any additives degraded the most.

\section*{Conclusion}\label{sec13}

    In this work, we have proposed the usage of MDS-Onto Open, an open-source project designed to provide the scientific community with practical solutions and tools to generate FAIR linked data guided by Interoperable Ontologies. 
    The MDS-Onto suite of tools is the backbone of semantically-driven study protocols, a framework in which data and metadata is comprehensively captured in its entire life cycle, spanning across all the different study stages in a research project. 
    We have showcased the applicability and use case of the tools in two studies that represent real-world experimental studies. 
    The first case study illustrates how different stages with their data and metadata are recorded throughout the research and how we structured the data based on the framework to transform all the data into linked format, capturing all the relevant information of the study in all stages. 
In the second case study, we investigated the degradation of PMMA under accelerated exposure testing. 
    We revisited the data from a previous work, organized, structured, cleaned, and created JSON-LDs, ontologies, and showed how semantic reasoning can be used on GraphDb. 
    We demonstrated that SPARQL queries can effectively traverse both direct and indirect connections within the KG, facilitating rapid information retrieval regarding degradation and providing new insights for subsequent research.

\section*{Declarations}

    \begin{itemize}
        \item \textbf{Funding}
        This material is based on research conducted at the Materials Data Science for Stockpile Stewardship Center of Excellence (MDS3-COE).
        This material (suspension data) is based upon work supported by the U.S. National Science Foundation Award EEC-2052776, EEC-2052662, and EEC-2435402 in the MDS-Rely IUCRC Center, under the NSF Solicitation: NSF 20-570 Industry-University Cooperative Research Centers Program.
        
        \item \textbf{Generative AI Usage}
        
        During the preparation of this work, the authors used Gemini to assist with grammar checking, rephrasing some of the manuscript text and creating icons for some of the figures.After using these tools, the authors reviewed and edited the content as needed and take full responsibility for the content of this publication.

        \item \textbf{Acknowledgments}
        This work made use of the High Performance Computing Resource in the Core Facility for Advanced Research Computing at Case Western Reserve University. 

        \item \textbf{ Competing interests}

        The authors declare that they have no known competing financial interests or personal relationships that could have appeared to influence the work reported in this paper.
       
        
        \item \textbf{Availability of data and materials}
        
        All ontology files (\texttt{.owl} and \texttt{.ttl} ), supportive documentation (\texttt{.html}) and \texttt{.json} files can be accessed and downloaded from  
        \href{https://cwrusdle.bitbucket.io/}{MDS-Onto Open website}
        
        The PMMA KG (JSON-LDs) are publicly available on \href{https://doi.org/10.17605/OSF.IO/9HPGW}{OSF}

        \item \textbf{Supplementary Information}
        NA

        \item \textbf{Author's contributions}
        E.I.B, R.H.F, Y.W. and L.S.B. provided guidance to the MDS-Onto Open Development Team.
        Q.D.T., H.H. A, M.F, and I.S contributed to the PMMA case study by organizing, cleaning, structuring, and analyzing the data.  They also created JSON-LDs, ontologies, and reasoning on GraphDb and wrote the PMMA case study. 
        G.P., R.M., V.T., S.L,R.K. K.H, and O.D  developed the packages and tools that are part of MDS-Onto. They also contributed to the discussion of their respective tools in the manuscript. 
        K. R. H. provided provided the infrastrucute support for the PMMA queries on GraphDB. 
        P.D, C. W. worked with the team to FAIRify the suspension data with I.G. They also wrote  the sections relatives to the formulated suspension case. 
    \end{itemize}

{68}



\end{document}